\documentclass[conference]{IEEEtran}
\IEEEoverridecommandlockouts

\usepackage{cite}
\usepackage{hyperref}
\usepackage{amsmath,amssymb,amsfonts}
\usepackage{algorithmic}
\usepackage{graphicx}
\usepackage{textcomp}
\usepackage{xcolor}
\def\BibTeX{{\rm B\kern-.05em{\sc i\kern-.025em b}\kern-.08em
    T\kern-.1667em\lower.7ex\hbox{E}\kern-.125emX}}
\begin{document}

\title{Toward Brain–Heart Interaction Analysis Using eECG Extracted from EEG\\
{}
\thanks{Accepted for publication at the 2026 IEEE-EMBS International Conference on Body Sensor Networks (BSN 2026). \textcopyright~2026 IEEE. Personal use of this material is permitted. Permission from IEEE must be obtained for all other uses, in any current or future media, including reprinting/republishing this material for advertising or promotional purposes, creating new collective works, for resale or redistribution to servers or lists, or reuse of any copyrighted component of this work in other works.}
}

\author{\IEEEauthorblockN{Moses Nkgari\IEEEauthorrefmark{1},
Yujiang Wang\IEEEauthorrefmark{2},
Alaa Alahmadi\IEEEauthorrefmark{1}}
\IEEEauthorblockA{\IEEEauthorrefmark{1} VI-CM (Visual Intelligence in Cardiac Monitoring) %
School of Computing, Newcastle University\\
\IEEEauthorrefmark{2} CNNP Lab (Computational Neurology, Neuroscience \& Psychiatry), School of Computing, Newcastle University\\
}}

\maketitle

\begin{abstract}
Sudden Unexpected Death in Epilepsy (SUDEP) involves complex interactions between neural and cardiac dysfunction, motivating the need for simultaneous electroencephalographic (EEG) and electrocardiographic (ECG) monitoring. However, access to synchronously recorded EEG–ECG datasets remains limited, constraining neurocardiac research and algorithm validation. While ECG contamination in EEG is conventionally removed as artefactual noise, these cardiac-related components contain physiological information that may be recoverable for cardiac analysis. In this study, we propose a four-tier observability framework for extracting embedded ECG signals (eECG) from EEG and evaluating their suitability for brain–heart interaction analysis. Given the established association between QT-interval prolongation and SUDEP, the framework assesses the feasibility of heart rate variability (HRV) and QT/QTc analysis using EEG-derived cardiac signals. Given the limited availability of public datasets suitable for validating eECG and the scarcity of directly comparable eECG studies, evaluation was performed using a physiologically informed reference framework derived from established ECG signal quality assessment literature, expert-defined ECG acceptability criteria, and physiological plausibility constraints.

Results demonstrate reduced observability across morphology-dependent tasks. Cardiac features associated with R-peak dynamics remained recoverable, with 98.89\% of segments supporting HRV estimation. However, only 32.16\% satisfied QT admissibility criteria, and 0.137\% met the strictest QT/QTc reliability criterion primarily due to limited T-wave observability, including cases of flat T-wave morphology. %
These findings indicate the feasibility of eECG as an opportunistic cardiac signal for timing-based neuro-cardiac analysis, while highlighting substantial limitations for morphology-dependent applications such as QT/QTc assessment. By repurposing cardiac activity conventionally treated as artefact in routinely acquired EEG as an opportunistic cardiac signal, the proposed framework provides an alternative approach for supporting neuro-cardiac investigation where suitable synchronously recorded EEG–ECG data are unavailable.
\end{abstract}


\section{Introduction}

\noindent Sudden Unexpected Death in Epilepsy (SUDEP) is one of the most critical unresolved risks in epilepsy research \cite{b1}. Increasing evidence suggests that SUDEP may occur from a neuro-cardiac regulation breakdown, implicating both central nervous system dysfunction and cardiac instability \cite{b2}. To adequately investigate this phenomenon, simultaneous monitoring of cardiac and neural interactions is a necessity, typically through electrocardiography (ECG) and electroencephalography (EEG) signals \cite{b1,b3}.

In many EEG-epilepsy studies, embedded cardiac traces (ECG signals) are deemed artifacts and removed during preprocessing \cite{b4,b5}. However, during scalp EEG acquisition, the cardiac electrical activity is inherently captured through volume conduction, particularly near reference and peripheral electrodes \cite{b4}. Therefore, in the absence of specialized ECG recordings, these embedded cardiac signals may contain recoverable physiological data that could be retrospectively used in neuro-cardiac analysis.

QT/QTc interval prolongation reflects abnormalities in ventricular repolarization and is associated with malignant ventricular arrhythmias, including Torsade de Pointes (TdP), and increased risk of sudden cardiac death; altered cardiac repolarization has also been investigated in relation to SUDEP \cite{b6}. Peri-ictal and inter-ictal changes in cardiac repolarization have been widely documented in SUDEP investigations, suggesting that seizure-related autonomic dysfunction may contribute to transient electro-physiological instability \cite{b7}.

Cardiac irregularities represent one aspect of the complex pathophysiology linked to SUDEP. In this context, evaluating the observability of cardiac information linked to timing and repolarization from EEG may serve as a prelude to further brain-heart studies; nonetheless, these characteristics should not be regarded as verified SUDEP biomarkers.

Signal quality assessment (SQA) determines whether physiological signals contain sufficient information for reliable downstream analysis \cite{b8}. ECG SQA commonly employs rule-based, signal-quality-index (SQI), and data-driven approaches to identify signal degradation and assess suitability for fiducial, morphological, and interval-based analysis \cite{b9,b10,b11},\cite{b13},\cite{b14}.

Existing ECG signal quality assessment (SQA) techniques primarily focus on binary acceptability classification and are largely designed for clinically acquired ECG signals \cite{b8,b15}. Their applicability to EEG-derived ECG (eECG) remains largely unexplored, particularly for morphology-dependent tasks such as QT/QTc analysis, which rely heavily on the observability of T-wave morphology and accurate delineation of its termination. Furthermore, the literature lacks a well-established physiological observability framework for evaluating which downstream cardiac analyses remain feasible under the structural constraints inherent to eECG signals.

\noindent This paper presents a task-aware four-tier physiological observability framework for determining whether cardiac information recoverable from eECG supports increasingly demanding downstream analyses. Rather than binary signal quality, hierarchical task-specific criteria assess structural validity, timing observability, morphology admissibility, and QT/QTc readiness. Tier attainment indicates physiological observability, not measurement accuracy or clinical validity against reference-standard ECG. Accordingly, this study neither predicts SUDEP nor establishes eECG-derived features as SUDEP biomarkers, but evaluates their observability for subsequent neuro-cardiac investigation. The main contributions of this work are:

\begin{enumerate}
\item A task-aware four-tier physiological observability framework for evaluating the feasibility of downstream cardiac analyses using embedded ECG (eECG) signals extracted from EEG.
\item A deterministic gated signal assessment pipeline that differentiates between timing-based cardiac features, suitable for peak detection, and morphology-dependent features requiring reliable delineation of waveform onsets, peaks, and offsets.
\item Given the limited availability of public datasets suitable for validating EEG-derived cardiac signals and the scarcity of directly comparable eECG studies, evaluation was conducted using a physiologically informed reference framework derived from established ECG signal quality assessment literature, expert-defined ECG acceptability criteria, and physiological plausibility bounds.

\item A formal distinction between timing observability and morphology observability, enabling task-specific assessment of cardiac inference feasibility from eECG.
\end{enumerate}

\section{METHODS}

\noindent The framework was implemented in Python using NumPy, SciPy, Pandas, Matplotlib, and PyEDFlib. The source code supporting this study is made publicly available at: \href{https://github.com/mnkgari/COMPUTATIONAL-BRAIN-HEART}{https://github.com/mnkgari/COMPUTATIONAL-BRAIN-HEART}.

The Mount Adora Epilepsy EEG Dataset \cite{b12}, consisting of 212 multichannel EEG recordings sampled at 128 Hz, was used to evaluate the proposed framework. Raw EEG signals were selected over preprocessed versions to preserve potential cardiac artefacts embedded within the recordings, which are typically attenuated or removed during standard artefact correction and EEG signal processing pipelines.

\begin{figure}[!t]
    \centering
    \includegraphics[width=0.85\columnwidth]{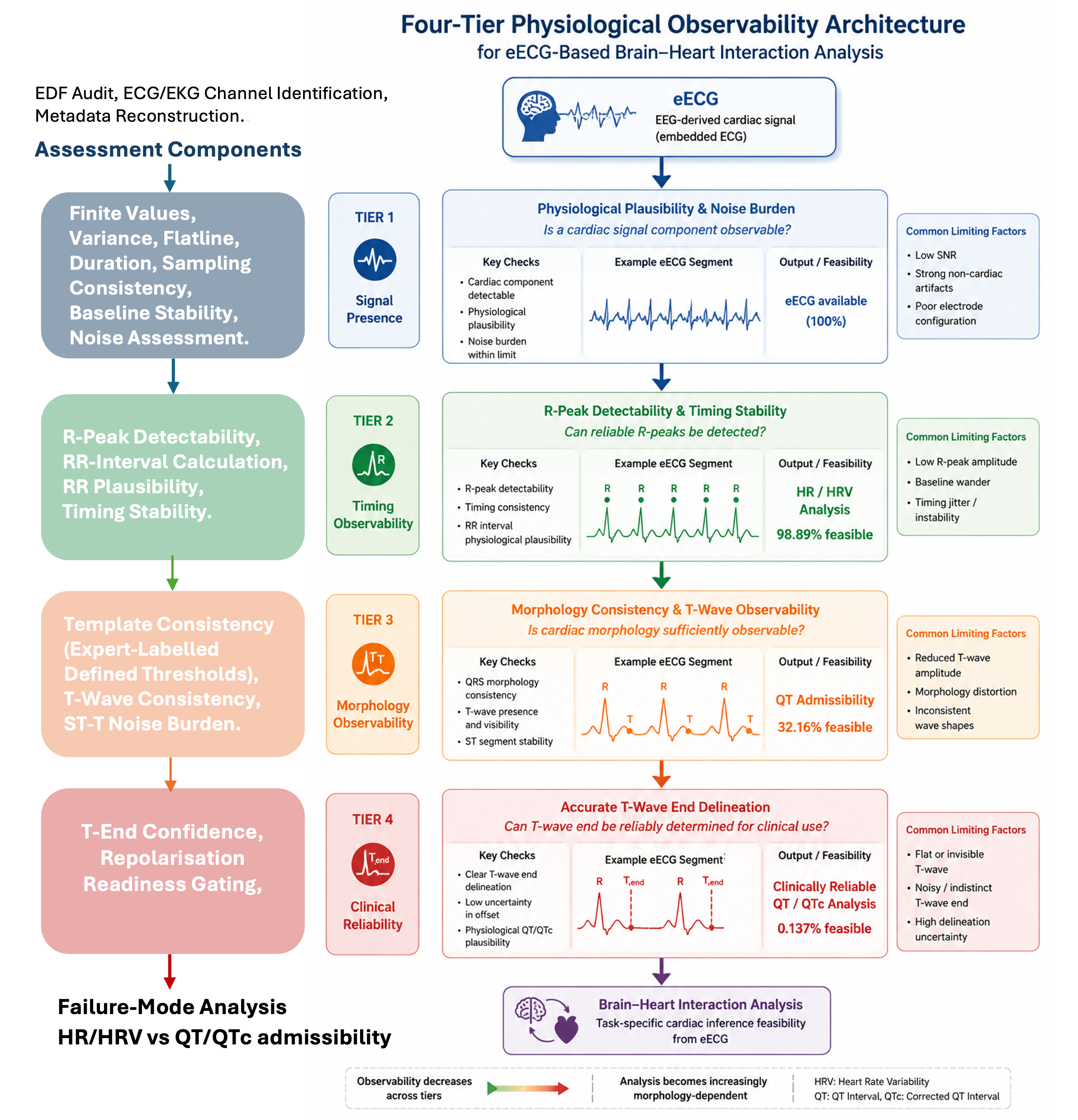}
    \caption{Four-tier eECG observability architecture.}
    \label{fig1:observability_architecture}
\end{figure}

The viability of cardiac inference from EEG-derived electrocardiographic signals (eECG) was assessed using a four-tier hierarchical observability framework designed to quantify the progressive recoverability of cardiac information from neurophysiological recordings. The framework evaluates signal quality along four increasing levels of physiological specificity: structural validity, timing observability, morphological admissibility, and QT/QTc readiness. These stages were applied sequentially to characterize the extent to which cardiac dynamics embedded within EEG could support clinically meaningful cardiac signal analysis, as shown in Figure \ref{fig1:observability_architecture}.

\textbf{Tier 1: Structural Validity Assessment:} Channel-label identification was used to identify candidate EEG channels containing potential cardiac artefacts from EDF recordings. Prior to analysis, recordings were subjected to structural integrity checks, including variance thresholding, flatline detection, duration validation, and sampling frequency consistency verification. Signals failing these criteria were excluded to ensure physiological plausibility for downstream cardiac observability analysis.

\textbf{Tier 2: Timing Observability Assessment:} To reduce baseline drift while preserving cardiac morphology, a light morphology-preserving band-pass filter (0.5–30 Hz) was applied. R-peaks were detected using a SciPy-based peak detection algorithm, and RR interval consistency was evaluated to assess feasibility for heart rate and heart rate variability (HRV) analysis. Timing observability was assessed using the QRS detection confidence score,
\setcounter{equation}{1}
\begin{equation}
Q_{\mathrm{QRS}}
=
\operatorname{clip}_{[0,1]}
\left(
0.45R + 0.30P + 0.25B
\right),
\label{eq:qrs_confidence}
\end{equation}

where $R$ denotes the fraction of physiologically plausible RR intervals
(0.30--2.00~s), $P$ denotes normalized peak prominence, and $B$ denotes
beat-count adequacy.

\textbf{Tier 3: Morphology Admissibility Assessment:} Validated signals were segmented into 10-second windows with 50\% overlap for local morphology analysis. Each segment was evaluated for cardiac morphology observability using QRS detectability (peak detection consistency), template matching stability, baseline stability, entropy-based variability, and T-wave visibility metrics. Morphology observability was assessed utilising T-wave endpoint confidence, quantified as

\begin{equation}
C_{T_{\mathrm{end}}}
=
\operatorname{clip}_{[0,1]}
\left[
\frac{A_T}{3\sigma_{\mathrm{STT}}+\varepsilon}
\left(
1-
\min\left(
1,
\frac{|x(T_{\mathrm{end}})-b|}
{\tau_b+\varepsilon}
\right)
\right)
\right],
\label{eq:tend_confidence}
\end{equation}
where $A_T$ denotes T-wave amplitude, $\sigma_{\mathrm{STT}}$
denotes variability within the ST--T region, $b$ is the estimated
baseline, $\tau_b$ is the baseline-return tolerance, and $\varepsilon$
is a small numerical constant preventing division by zero.

\textbf{Tier 4: QT/QTc Readiness Assessment:} Segments lacking sufficient repolarization observability were excluded using a QT-focused quality gating framework. QT/QTc readiness was defined by the ability to reliably identify both ventricular depolarization (QRS onset) and repolarization endpoints (T-wave termination) under physiological plausibility constraints. In the absence of a validated eECG-specific signal quality framework, evaluation was performed using a physiologically informed reference framework derived from established ECG signal quality assessment literature, expert-defined ECG acceptability criteria, and physiological plausibility constraints. QT/QTc readiness was assessed using the QT admissibility gate formula,

\begin{equation}
\begin{aligned}
G_{\mathrm{QT}}=\mathbb{1}\big[&
Q_{\mathrm{QRS}}\geq0.55 \land A_{\mathrm{RR}}\leq0.30 \\
&\land C_{\mathrm{temp}}\geq0.55 \land C_T\geq0.55 \\
&\land C_{T_{\mathrm{end}}}\geq\tau_{T_{\mathrm{end}}} \land \neg N_{\mathrm{STT}} \\
&\land N_{\mathrm{QT}}\geq3
\land QT\in[180,650]\,\mathrm{ms}
\big].
\end{aligned}
\label{eq:qt_gate}
\end{equation}
where $A_{\mathrm{RR}}$ denotes the RR-artifact fraction,
$C_{\mathrm{temp}}$ denotes template consistency, $C_T$ denotes
T-wave consistency, $N_{\mathrm{STT}}$ denotes the ST--T noise flag,
and $N_{\mathrm{QT}}$ denotes the number of valid QT beats.
The threshold $\tau_{T_{\mathrm{end}}}$ was defined as the 25th
percentile of non-zero $C_{T_{\mathrm{end}}}$ values in the healthy
subset ($\tau_{T_{\mathrm{end}}}=0.0695$).
Segments additionally satisfying
$C_{T_{\mathrm{end}}}\geq0.75$ and
$C_{\mathrm{temp}}\geq0.70$ were designated as the
highest-confidence QT/QTc category. These criteria operationalize progressively stringent task-specific observability requirements and are intended for signal-level gating rather than as clinically validated diagnostic thresholds.

\section{RESULTS}
\noindent \textbf{Structural Validity and eECG Isolation:} Of the 212 EEG recordings, 209 (98.6\%) satisfied structural validity criteria and were included in downstream analysis. All included recordings met duration, finite-value, and sampling-frequency consistency requirements, and 208 (99.5\%) additionally passed flat-line rejection. Baseline stability analysis revealed heterogeneous low-frequency drift characteristics, with stable baselines observed in 36.4\% of recordings, moderate drift in 31.1\%, and severe instability in 32.5\%. Despite this variability, all structurally valid recordings from both epilepsy and healthy groups retained identifiable cardiac-like activity with consistent QRS morphology. Motion artifacts were minimal, and high-frequency noise contamination was negligible across the dataset.

\noindent \textbf{Timing Observability:} R-peaks were successfully detected in all 209 structurally valid recordings. Temporal observability analysis showed that 98.89\% of valid segments preserved sufficient RR interval consistency for heart rate and heart rate variability (HRV) estimation. A total of 42,090 overlapping 10-second segments were generated for subsequent analysis, with segments exhibiting invalid values or near-zero variance excluded from morphology-dependent evaluation. These results indicate strong preservation of temporal cardiac structure within EEG-derived cardiac signals.

\begin{figure}[!t]
    \centering
    \includegraphics[width=0.70\columnwidth]{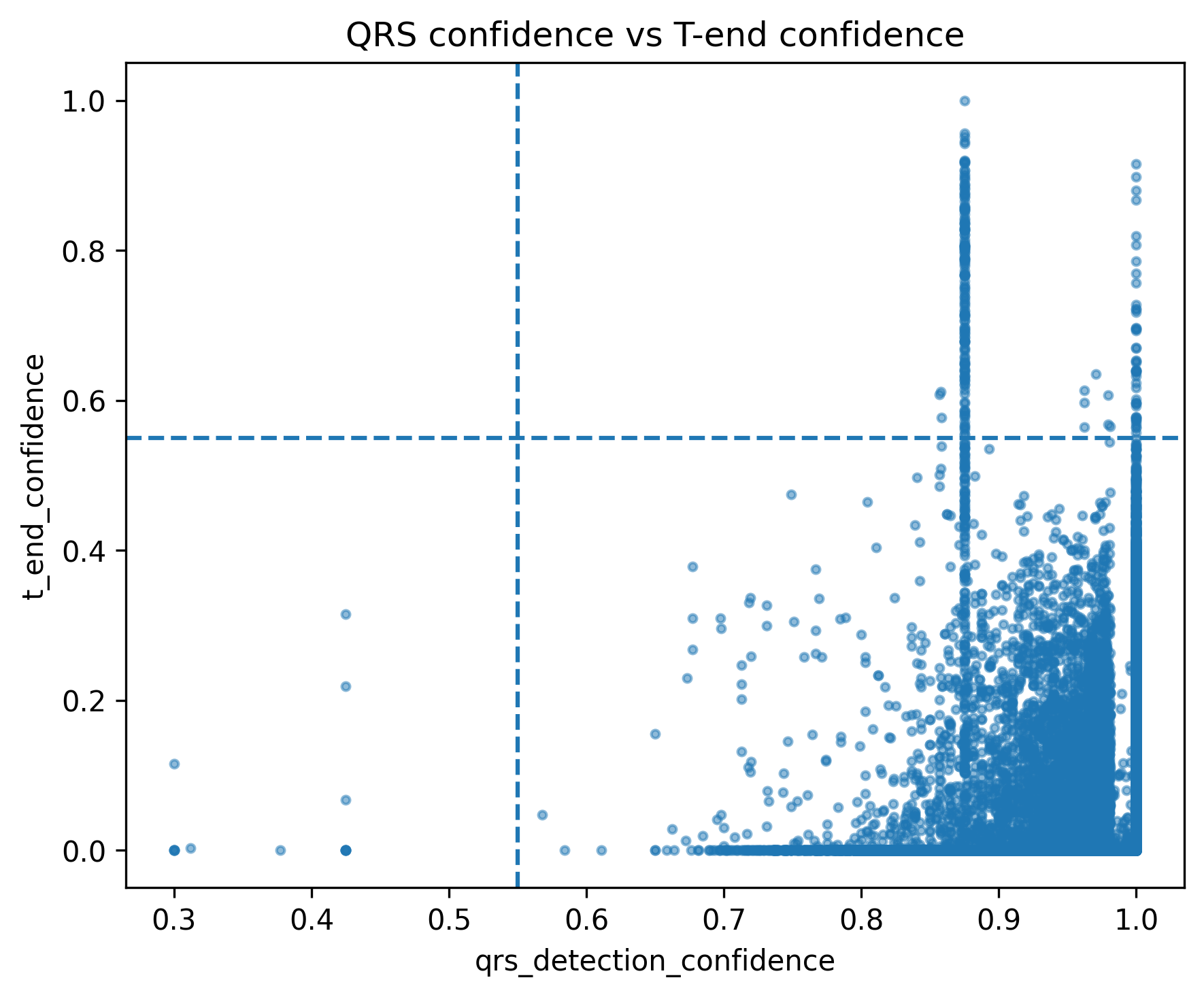}
    \caption{The QRS detection confidence versus the T-wave endpoint observability across morphology-sensitive eECG segments. The mean confidence was 0.976 for the QRS and 0.091 for the T-wave, on a 0–1 scale, where 1 indicates high confidence.}
    \label{fig2:qrs_vs_tend}
\end{figure}

\noindent \textbf{Morphology Observability and QT Feasibility:} QT/QTc eligibility analysis demonstrated a progressive reduction in observability across morphology-dependent tasks. While QRS detectability remained high (mean confidence = 0.976), repolarization endpoint observability was substantially reduced (mean T-end confidence = 0.091), as shown in Figure \ref{fig2:qrs_vs_tend}. From the 42,090 QT-oriented segments, 13,534 (32.16\%) fulfilled the QT-usability criteria, while 0.137\% met the strictest QT/QTc reliability criterion. Failure-mode analysis identified two primary degradation patterns: non-detectable T-wave termination and reduced T-wave visibility, including cases of flat T-wave morphology. The low mean T-end confidence reflects poor reliability in repolarization feature estimation. These findings indicate that repolarization features (T-wave) are substantially less robust than depolarization features (QRS), consistent with the high QRS confidence observed across all eECG signals.

\noindent Tier-wise quantitative characterisation demonstrated progressively reduced cardiac observability with increasing task specificity. Tier 2 preserved RR-based timing observability in 98.89\% of segments. At Tier 3, QRS detection confidence (mean = 0.976; median = 1.000), template consistency (mean = 0.847; median = 0.956), and T-wave consistency (mean = 0.820; median = 0.968) remained high. At Tier 4, 13,534/42,090 10-s segments (32.16\%) met QT-usability criteria, while T-end confidence declined markedly (mean = 0.091; median = 0.052; IQR = 0.000–0.157). These findings demonstrate greater preservation of timing and general morphology than the precise repolarisation information required for QT/QTc assessment.

\section{Discussion}

\noindent The proposed framework demonstrates that, despite significant degradation in repolarization morphology, EEG-derived cardiac signals preserve temporally meaningful physiological information relevant for heart rate and rhythm analysis. This distinction is particularly important for SUDEP-oriented neuro-cardiac studies, where synchronized ECG recordings are often unavailable in retrospective EEG datasets.
In the context of SUDEP research, this distinction is relevant because autonomic and cardiac disturbances form part of a broader multi-factorial pathophysiology, while repolarization abnormalities have also been investigated as potential indicators of cardiac vulnerability in epilepsy. Thus, these results establish signal-level observability for subsequent investigation of such phenomena, rather than evidence of association with, or prediction of, SUDEP.

Unlike traditional ECG signal quality assessment approaches that produce binary quality labels, the proposed method introduces a hierarchical and task-dependent observability construct. The results indicate that increasing morphological complexity in physiological inference tasks imposes progressively stricter signal fidelity requirements, with repolarization-dependent measures exhibiting the highest sensitivity to signal degradation. These findings suggest that opportunistic cardiac sensing from EEG recordings may support neuro-cardiac analysis in environments with limited multi-modal recording infrastructure and annotation resources. However, the marked reduction in QT/QTc readiness highlights the necessity of confidence-aware gating mechanisms prior to morphology-sensitive downstream analysis.

Several limitations are noted. The scarcity of suitable publicly available synchronised EEG–ECG datasets motivated re-purposing of inherent cardiac information in EEG (eECG) while restricting direct validation against reference ECG. Accordingly, the framework assesses task-specific observability rather than measurement accuracy or clinical validity. The study also relies on standard ECG quality criteria because validated eECG-specific SQA frameworks and reference datasets remain limited. Future work should focus on eECG-specific SQA and optimisation of improved T-wave recovery, T-end detection, adaptive denoising, and morphology-preserving enhancement. It will also apply the framework to a simultaneously recorded EEG–ECG epilepsy monitoring unit cohort for reference-based measurement validation. The results should not be construed as SUDEP risk indicators or predictors as no SUDEP outcomes were assessed.

\section{Conclusion}

\noindent  This study introduced a task-aware four-tier observability framework for evaluating task-specific cardiac observability from cardiac artefacts embedded in EEG. The results demonstrate that temporal cardiac features associated with heart rate and heart rate variability are largely observable, whereas morphology-dependent QT/QTc assessment is substantially constrained by reduced T-wave observability. The framework provides a computationally interpretable mechanism for distinguishing between temporally observable and morphology-dependent physiological regimes in structurally constrained recordings. These findings support the feasibility of re-purposing cardiac information embedded in routinely acquired EEG for opportunistic neuro-cardiac analysis and future investigation of cardiac phenomena relevant to SUDEP, while requiring further validation using simultaneously recorded reference ECG.

\vspace{12pt}
\color{red}

\end{document}